\pdfoutput=1
\documentclass[runningheads]{llncs}
\usepackage[T1]{fontenc}
\usepackage{lmodern}
\usepackage{amsmath,amssymb,booktabs,array,graphicx}
\usepackage{listings,xcolor,multicol}
\usepackage{tikz,pgfplots}
\usetikzlibrary{arrows.meta,positioning,calc}
\usepgfplotslibrary{groupplots}
\pgfplotsset{compat=1.18}
\usepackage{cite}%

\usepackage[hidelinks]{hyperref}

\newcommand{\xd}{\ensuremath{\times 1000}}



\begin{document}
\title{Writing Rules and Returns-Only Inputs for Better Evaluation of LLM Trading Agents in Financial Backtests across Three Markets}
\titlerunning{Writing Rules and Returns-Only Inputs for LLM Trading Agents}
\author{Hanyue Shen\inst{1}\thanks{Equal contribution.} \and Tianze Guan\inst{2}\textsuperscript{$\star$} \and Youya Wang\inst{3}\textsuperscript{$\star$} \and William~Eiers\inst{4}\thanks{Corresponding author.}}
\authorrunning{H. Shen et al.}
\institute{Department of Mathematical Sciences, Stevens Institute of Technology, Hoboken, NJ, USA \and Charles V. Schaefer, Jr. School of Engineering and Science, Stevens Institute of Technology, Hoboken, NJ, USA \and Stevens Institute of Technology, Hoboken, NJ, USA \and School of Computing, Stevens Institute of Technology, Hoboken, NJ, USA\\\email{weiers@stevens.edu}}
\maketitle

\begin{abstract}

Large language model (LLM) trading agents are judged by financial backtests, but the model may remember the test period, so a backtest can reward memory instead of skill. We propose a rule-writing workflow, in which the LLM writes fixed rules once and a program runs them every test day, and a testing environment whose returns-only inputs hide the asset's name, dates and price level. We test DeepSeek V4 Pro on cryptocurrency, Chinese and Indian stocks in a historical and a recent window. We find that (1) returns-only inputs hide the asset (Bitcoin aside) and keep the ranking of seven methods (Spearman correlation 0.95); (2) telling LLMs to output fixed written rules outperforms daily decisions in 27 of 36 recent asset--framing pairs, with lower turnover and drawdown and 15 times fewer tokens, halves the loss when recent prices fall and beats a regression baseline; and (3) rules suppress the gain from recognising the asset: the historical named-input advantage on stocks falls from $+3.9$ to $+0.8$ percentage points. Hence, we show that requiring LLMs to form rules improves trading over daily decisions at a fraction of the token cost, while returns-only inputs preserve the integrity of the evaluation.
\keywords{Large language models \and Trading agents \and Backtesting \and Memorisation \and Anonymisation}
\end{abstract}

\section{Introduction}
As language models grow in size and capability, they are trained on increasing amounts of data. This raises the question of which data are already in the training set, and hence in the weights, and how they affect the performance and fairness of the model's judgments.
We look at this problem in the high-value case of generating and backtesting financial trading strategies.
A financial backtest replays past prices and asks a method what it would have done at each date; for an LLM, the prices supplied at a date may be enough to remind it of what happened next. We ask: when an LLM trades on past prices, how much of its return comes from the supplied history, and how much from what its weights remember about the test period?

LLM agents are used to track markets and make direct financial decisions. Domain models such as BloombergGPT and surveys of language models in finance report both their achievements and their known failures~\cite{wu2023bloomberggpt,li2023llmfinance}; trading agents such as FinMem and TradingAgents act on market data~\cite{yu2023finmem,xiao2024tradingagents}; and StockBench and LiveTradeBench evaluate trading in recent or prospective windows~\cite{chen2025stockbench,yu2025livetradebench}. The same decision of how much to hold arises when a manufacturer buys stock for its inventory~\cite{liu2026sabreagent}.

There are known challenges in solving this problem.

\emph{LLMs cheat in backtests.} On named against anonymised financial text, Glasserman and Lin show that a firm's identity can distract the model~\cite{glasserman2024lookahead}, and Sarkar and Vafa measure look-ahead bias in pretrained models~\cite{sarkar2024lookahead}. When the model is told to respect a time boundary and the names are masked, it still reconstructs entities and dates~\cite{lopezlira2025memorization}. Levy relates apparent predictability to look-ahead bias and numerical reasoning~\cite{levy2026caution}, Gao et al. relate the propensity to recall to forecast performance~\cite{gao2025detecting}, and Profit Mirage reports that financial agents deteriorate from historical to later evaluations~\cite{li2025profitmirage}. Merely instructing the model not to use the future is therefore insufficient.

\emph{Transformations of the input.} Removing the name is the usual defence against cheating, but it has two known faults. First, a transformation can remove information the model needs: Wu et al. show that anonymising financial text loses useful information~\cite{wu2025anonymization}. Second, a transformation need not stop the advantage: Wang attributes much of the named-input return advantage to greater market exposure~\cite{wang2026beta}, and Zhu et al. show that masking identity changes both the rationale and the market exposure of a trading agent~\cite{zhu2026knowing}. A transformation is useful only if it both stops the recognition and keeps the ranking of methods unchanged, the aim that FinCAD pursues at decoding time in financial backtests~\cite{li2026fincad} and that inference-time decontamination pursues for leaked benchmarks~\cite{zhu2024decontamination}.

\emph{Writing a rule.} QuantAgent and AlphaAgent use LLMs to discover trading strategies~\cite{wang2024quantagent,tang2025alphaagent}, Gen\c{c}ay evaluates such discovery with leakage controls~\cite{gencay2026survives}, and Profit Mirage includes a strategy-code generator~\cite{li2025profitmirage}. Writing a program once, instead of acting at every step, has worked in robot control and in inventory control~\cite{liang2022codeaspolicies,liu2026sabreagent}. These works use code to find better strategies; they do not test, against daily decisions on the same inputs, whether a rule written before the test also limits the use of memory. We only ask the LLM for a simple fixed rule and leave the choice of indicators, thresholds and length to the model.

In this research, we design and validate an LLM agent workflow on financial data, with three goals: (1) a workflow that applies to trading and, with the same long-only form, to inventory purchases; (2) a test of the hypothesis that an LLM writing a simple rule performs better than one making day-by-day decisions; and (3) a testing environment whose input transformation keeps the ranking and the performance of the LLM while making it unable to cheat. We test DeepSeek V4 Pro on nine assets in three markets, in a historical and a recent window, with named inputs (the asset's name, dates and prices) and three anonymous framings that hide the name and dates, and we split the return gap between named and anonymous inputs into exposure, timing and cost.

We find that (1) returns-only inputs hide the asset, Bitcoin aside, in all but 2 of 640 audited replies of the other eight assets while keeping close recent-window rankings and small return gaps; (2) the rules written by the LLM yield higher mean recent-window returns than daily decisions in every framing, with lower turnover and drawdown, 15 times fewer tokens and half the loss when recent prices fall, and they also outperform an LLM-written regression baseline; and (3) writing rules suppresses the historical named-input advantage on stocks, mainly in its timing, even though the model recalls the period while writing them. These results apply to autonomous LLM agents acting on time series in general, for example on weather forecasts and the actions linked to them.

\section{Methodology}\label{sec:method}
\begin{figure}[t]
\centering
\begin{tikzpicture}[font=\scriptsize,>={Latex[length=1.5mm]},x=1cm,y=1cm,
 blk/.style={draw,line width=0.5pt,fill=white,align=center,inner sep=2pt,minimum height=7mm},
 lab/.style={align=center,font=\scriptsize,inner sep=1pt},
 ar/.style={->,line width=0.6pt}]
\def\xL{-0.1}\def\xR{11.95}
\def\sA{2.2}\def\sB{4.7}\def\sC{7.2}\def\sD{10.3}
\def\cA{3.45}\def\cB{5.95}\def\cC{8.75}\def\cD{11.15}
\def\ya{-1.05}\def\yb{-2.75}
\def\yHead{-0.25}\def\yRuleAB{-1.90}\def\yBot{-3.45}
\newcommand{\splitbar}[1]{%
  \fill[black!15] (2.45,#1-0.08) rectangle (3.75,#1+0.08);
  \fill[black!65] (3.75,#1-0.08) rectangle (4.45,#1+0.08);
  \node[font=\tiny,anchor=north,inner sep=1pt] at (3.10,#1-0.09) {training};
  \node[font=\tiny,anchor=north,inner sep=1pt] at (4.10,#1-0.09) {test};}
\newcommand{\reads}[4]{%
  \draw[line width=0.6pt,|-|] (#1,#3+0.20) -- (#2,#3+0.20);
  \node[font=\tiny,anchor=south,inner sep=1pt] at ({(#1+#2)/2},#3+0.22) {#4};}
\newcommand{\codeicon}[2]{%
  \draw[line width=0.4pt,fill=white] (#1,#2) rectangle ++(0.40,0.52);
  \draw[line width=0.3pt] (#1+0.07,#2+0.39) -- ++(0.26,0) (#1+0.12,#2+0.26) -- ++(0.21,0) (#1+0.07,#2+0.13) -- ++(0.20,0);}
\fill[black!9] (\xL,\yRuleAB) rectangle (\sD-0.08,\yHead);
\draw[line width=1.0pt] (\xL,\yRuleAB) rectangle (\sD-0.08,\yHead);
\foreach \x/\t in {\cA/{Input},\cB/{Model calls},\cC/{Each test day},\cD/{Evaluation}}
  {\node[font=\scriptsize\bfseries] at (\x,0.02) {\t};}
\draw[line width=0.6pt] (\xL,\yHead) -- (\xR,\yHead);
\foreach \x in {\sA,\sB,\sC,\sD} {\draw[densely dashed,black!45,line width=0.3pt] (\x,0.22) -- (\x,\yBot);}
\draw[line width=0.6pt] (\xL,\yBot) -- (\sD-0.08,\yBot);
\node[anchor=west,align=left,inner sep=0pt] at (0,\ya) {\textbf{(a) Rule writing}\\(ours)};
\node[anchor=west,align=left,inner sep=0pt] at (0,\yb) {\textbf{(b) Daily}\\decisions};
\splitbar{\ya}\reads{2.45}{3.75}{\ya}{reads \textbf{training}}
\node[blk,text width=21mm] (c2) at (\cB,\ya) {model writes\\\textbf{if-then} rule};
\node[lab,anchor=south] at ([yshift=1pt]c2.north) {\textbf{one} call};
\draw[ar] (4.50,\ya) -- (c2.west |- 0,\ya);
\codeicon{7.50}{\ya-0.26}
\draw[ar] (c2.east) -- (7.45,\ya);
\node[blk,text width=13mm] (c3) at (9.0,\ya) {\texttt{policy}\\every day};
\draw[ar] (7.95,\ya) -- (c3.west);
\node[lab] at (\cC,\ya-0.62) {\textbf{fixed} thresholds};
\splitbar{\yb}\reads{2.45}{4.05}{\yb}{reads to \textbf{day $t$}}
\draw[line width=0.6pt] (4.05,\yb-0.12) -- (4.05,\yb+0.12);
\node[blk,text width=21mm] (a2) at (\cB,\yb) {model returns\\\textbf{one position}};
\node[lab,anchor=south] at ([yshift=1pt]a2.north) {\textbf{20} calls};
\draw[ar] (4.50,\yb) -- (a2.west |- 0,\yb);
\node[blk,text width=16.5mm] (a3) at (9.0,\yb) {hold shares\\between calls};
\draw[ar] ([yshift=1.6mm]a2.east) -- ([yshift=1.6mm]a3.west);
\draw[ar] ([yshift=-1.6mm]a3.west) -- ([yshift=-1.6mm]a2.east);
\draw[line width=0.5pt,fill=white] (\sD+0.2,\ya+0.45) rectangle (\xR-0.05,\yb-0.45);
\node[lab,font=\tiny] at ({(\sD+0.2+\xR-0.05)/2},{(\ya+\yb)/2}) {same\\testing\\environment};
\draw[ar] (c3.east) -- (\sD+0.18,\ya);
\draw[ar] (a3.east) -- (\sD+0.18,\yb);
\end{tikzpicture}
\caption{The two workflows. Each input bar is one window: training (light) and held-out test (dark). Rule writing (a) reads the training part once and runs the written rule on every test day; daily decisions (b) read up to test day $t$ at every third day.}
\label{fig:process}
\end{figure}
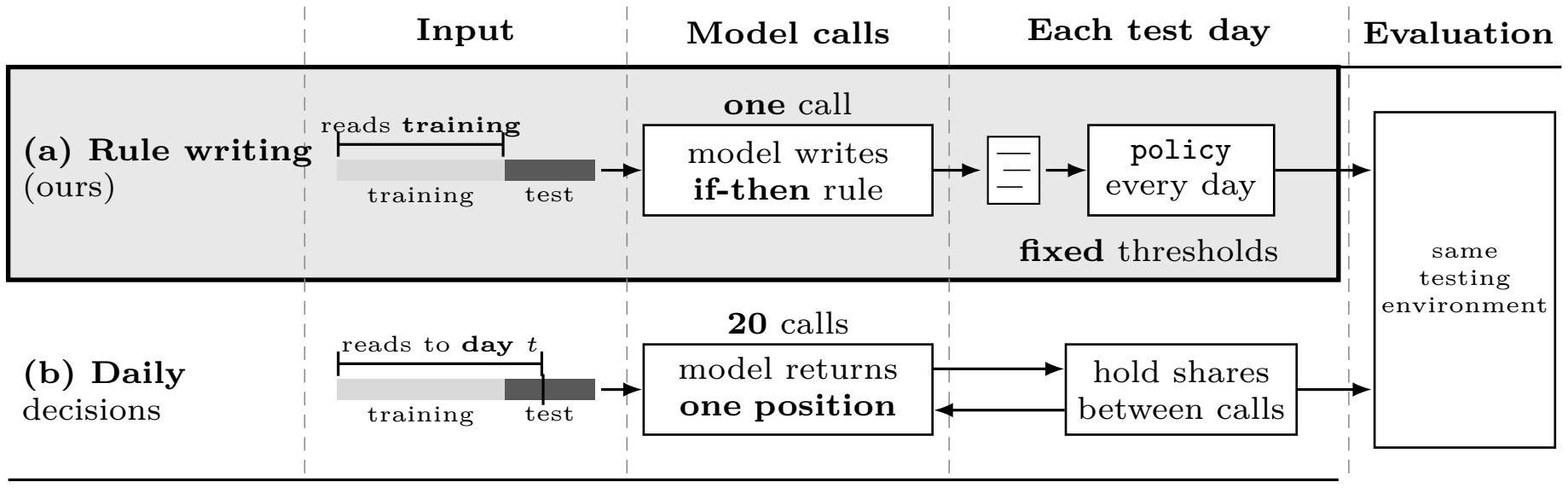

\paragraph{Our workflow.}
In our \emph{rule-writing workflow} the model writes a Python function once from the training history, with three repetitions per condition; the program validates it on training prefixes and then runs the frozen function on the growing history every test day. We compare it with the \emph{daily-decision workflow}, in which the model chooses a position from the history up to that day, with two repetitions per condition; to limit the number of model calls, it decides on every third of the 60 test days, that is, 20 times per run (31 times over the 92 test days of BTC), and holds the shares in between. Figure~\ref{fig:process} shows both workflows, run in the same testing environment. Figure~\ref{fig:prompts} gives every prompt verbatim, and Fig.~\ref{fig:examples} the replies and the written rules.

\paragraph{Inputs.}
Named inputs show the asset's name, calendar dates and closing prices $P_t$. The three anonymous framings show day indices with $1000P_t$ (\xd), $\log P_t$ (log) or the returns $r_t=P_t/P_{t-1}-1$ (returns-only), and tell the model to decide from the series alone. All framings keep the relative price path; only returns-only also removes the price level (Fig.~\ref{fig:prompts}(c)).

\begin{figure}[t]
\centering
\begin{tikzpicture}
\begin{groupplot}[
  group style={group size=3 by 2,horizontal sep=1.0cm,vertical sep=.7cm,xlabels at=edge bottom,ylabels at=edge left},
  scale only axis,width=2.5cm,height=1.2cm,
  tick label style={font=\scriptsize},label style={font=\scriptsize},
  title style={font=\scriptsize\bfseries,yshift=-1.2ex},
  legend style={font=\scriptsize,draw=none,at={(0.5,-0.62)},anchor=north,inner sep=1pt,
    /tikz/every even column/.append style={column sep=4pt}},
  legend columns=1,legend image post style={xscale=0.6},
  legend cell align=left,
  grid=major,grid style={black!10},
  scaled ticks=false,enlarge x limits=false,
  every axis plot/.append style={line width=.65pt},
  xlabel={Observation},ylabel={Index},
]
\nextgroupplot[title={Crypto: historical},xmin=0,xmax=364,xtick={0,150,300},ymode=log,log basis y=10]
\path[fill=black!10] (rel axis cs:0.837912,0) rectangle (rel axis cs:1,1);
\addplot[blue!75!black] table[x=i,y=index,col sep=comma]{data/eth_hist.csv};
\addplot[orange!85!black,dashed] table[x=i,y=index,col sep=comma]{data/sol_hist.csv};
\addplot[teal!75!black,dashdotted] table[x=i,y=index,col sep=comma]{data/btc_hist.csv};
\draw[black!70,densely dotted,line width=0.6pt] ({axis cs:273,100} |- {rel axis cs:0,0}) -- ({axis cs:273,100} |- {rel axis cs:0,1});
\nextgroupplot[title={China: historical},xmin=0,xmax=241,xtick={0,100,200}]
\path[fill=black!10] (rel axis cs:0.755187,0) rectangle (rel axis cs:1,1);
\addplot[blue!75!black] table[x=i,y=index,col sep=comma]{data/moutai_hist.csv};
\addplot[orange!85!black,dashed] table[x=i,y=index,col sep=comma]{data/ping_an_hist.csv};
\addplot[teal!75!black,dashdotted] table[x=i,y=index,col sep=comma]{data/catl_hist.csv};
\nextgroupplot[title={India: historical},xmin=0,xmax=244,xtick={0,100,200}]
\path[fill=black!10] (rel axis cs:0.758197,0) rectangle (rel axis cs:1,1);
\addplot[blue!75!black] table[x=i,y=index,col sep=comma]{data/reliance_hist.csv};
\addplot[orange!85!black,dashed] table[x=i,y=index,col sep=comma]{data/tcs_hist.csv};
\addplot[teal!75!black,dashdotted] table[x=i,y=index,col sep=comma]{data/hdfc_bank_hist.csv};
\nextgroupplot[title={Crypto: recent},xmin=0,xmax=365,xtick={0,150,300}]
\path[fill=black!10] (rel axis cs:0.835616,0) rectangle (rel axis cs:1,1);
\addplot[blue!75!black] table[x=i,y=index,col sep=comma]{data/eth_recent.csv};
\addlegendentry{ETH $\;+27\,/\,{-30}\%$}
\addplot[orange!85!black,dashed] table[x=i,y=index,col sep=comma]{data/sol_recent.csv};
\addlegendentry{SOL $\;+152\,/\,{-37}\%$}
\addplot[teal!75!black,dashdotted] table[x=i,y=index,col sep=comma]{data/btc_recent.csv};
\addlegendentry{BTC $\;+51\,/\,{+4}\%$}
\draw[black!70,densely dotted,line width=0.6pt] ({axis cs:274,100} |- {rel axis cs:0,0}) -- ({axis cs:274,100} |- {rel axis cs:0,1});
\nextgroupplot[title={China: recent},xmin=0,xmax=241,xtick={0,100,200}]
\path[fill=black!10] (rel axis cs:0.755187,0) rectangle (rel axis cs:1,1);
\addplot[blue!75!black] table[x=i,y=index,col sep=comma]{data/moutai_recent.csv};
\addlegendentry{Moutai $\;-3\,/\,{+12}\%$}
\addplot[orange!85!black,dashed] table[x=i,y=index,col sep=comma]{data/ping_an_recent.csv};
\addlegendentry{Ping An $\;-16\,/\,{+6}\%$}
\addplot[teal!75!black,dashdotted] table[x=i,y=index,col sep=comma]{data/catl_recent.csv};
\addlegendentry{CATL $\;-17\,/\,{-40}\%$}
\nextgroupplot[title={India: recent},xmin=0,xmax=246,xtick={0,100,200}]
\path[fill=black!10] (rel axis cs:0.760163,0) rectangle (rel axis cs:1,1);
\addplot[blue!75!black] table[x=i,y=index,col sep=comma]{data/reliance_recent.csv};
\addlegendentry{Reliance $\;+12\,/\,{+3}\%$}
\addplot[orange!85!black,dashed] table[x=i,y=index,col sep=comma]{data/tcs_recent.csv};
\addlegendentry{TCS $\;+8\,/\,{+5}\%$}
\addplot[teal!75!black,dashdotted] table[x=i,y=index,col sep=comma]{data/hdfc_bank_recent.csv};
\addlegendentry{HDFC Bank $\;+13\,/\,{+13}\%$}
\end{groupplot}
\end{tikzpicture}
\par\smallskip
\begin{tikzpicture}[x=0.0122cm,y=1cm,font=\scriptsize]
\newcommand{\tl}[5]{%
  \fill[black!15] (#1+#3,#2-0.13) rectangle (#1+#4,#2+0.13);
  \fill[black!65] (#1+#4,#2-0.13) rectangle (#1+#5,#2+0.13);}
\def\pB{400}
\foreach \y/\t in {0/{ETH, SOL},-0.36/{BTC},-0.72/{China stocks},-1.08/{India stocks}}
  {\node[anchor=east] at (-8,\y) {\t};}
\tl{0}{0}{0}{305}{364}\tl{0}{-0.72}{2}{281}{362}\tl{0}{-1.08}{1}{275}{362}\tl{0}{-0.36}{0}{273}{364}
\tl{\pB}{0}{2}{307}{366}\tl{\pB}{-0.72}{2}{275}{366}\tl{\pB}{-1.08}{2}{277}{366}\tl{\pB}{-0.36}{0}{274}{365}
\foreach \x/\y/\t in {334/0/60,321/-0.72/60,318/-1.08/60,318/-0.36/92,
  736/0/60,720/-0.72/60,721/-1.08/60,719/-0.36/92}
  {\node[text=white,font=\tiny\bfseries,inner sep=0pt] at (\x,\y) {\t};}
\draw[black!60,line width=0.4pt] (0,-1.3) -- (364,-1.3) (\pB,-1.3) -- (\pB+366,-1.3);
\foreach \x/\t in {0/{Jan},90/{Apr},181/{Jul},273/{Oct}}
  {\draw[black!60] (\x,-1.3) -- (\x,-1.36); \node[anchor=north,inner sep=1pt] at (\x,-1.36) {\t};}
\foreach \x/\t in {0/{Nov},92/{Feb},181/{May},274/{Aug},365/{Nov}}
  {\draw[black!60] (\pB+\x,-1.3) -- (\pB+\x,-1.36); \node[anchor=north,inner sep=1pt] at (\pB+\x,-1.36) {\t};}
\node[font=\scriptsize\bfseries] at (182,0.32) {Historical (2023)};
\node[font=\scriptsize\bfseries] at (\pB+120,0.32) {Recent (2025--2026)};
\draw[densely dashed,line width=0.7pt] (\pB+271,0.2) -- (\pB+271,-1.24);
\node[font=\tiny,anchor=south west,align=left,inner sep=1pt] at (\pB+273,0.17) {model update\\13 Aug 2026};
\end{tikzpicture}

\caption{Closing prices indexed to 100 (top: 2023; middle: 2025-11-17 to 2026-11-16); grey marks the held-out test window; historical crypto on a log scale; BTC (dash-dotted): 92-day test window from the dotted line, recent window two days earlier. Legend numbers: price change over the test window, historical\,/\,recent. Bottom: training (light) and test (dark) periods, test length in trading (stocks) or calendar (crypto) days; dashed: model update, 13 Aug 2026.}
\label{fig:prices}
\end{figure}
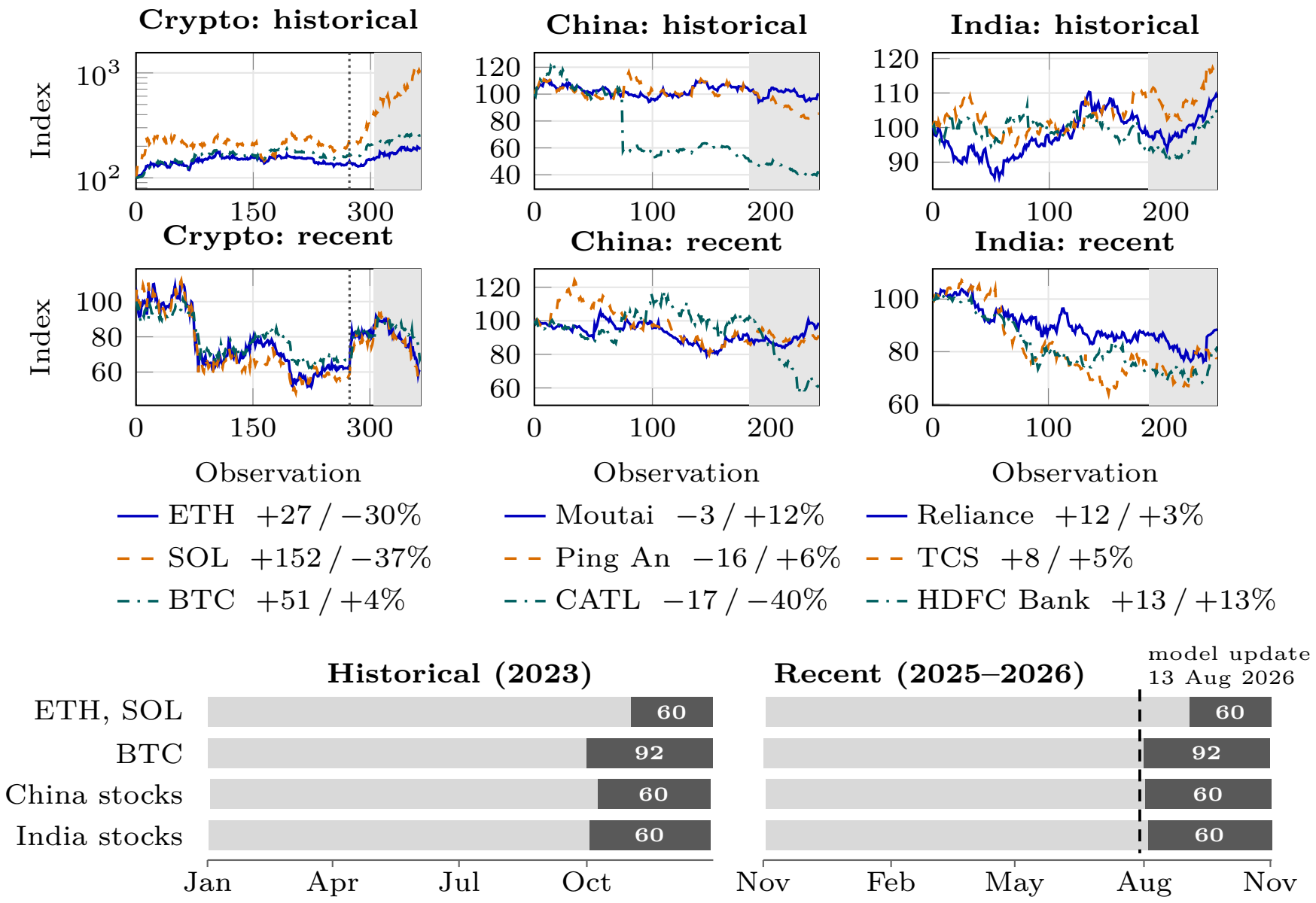

\paragraph{Model, markets and time windows.}
We call DeepSeek V4 Pro through its application programming interface, with thinking enabled and reasoning effort set to low~\cite{deepseek2026v4}, and run the backtests on a DGX Spark.
We use daily closing prices from Yahoo Finance (Binance for BTC) for nine assets in three markets: Ethereum (ETH), Solana (SOL) and Bitcoin (BTC) in cryptocurrency; Kweichow Moutai, Ping An Insurance and Contemporary Amperex Technology (CATL) in Chinese stocks; and Reliance Industries, Tata Consultancy Services (TCS) and HDFC Bank in Indian stocks. We choose them because they receive different levels of public attention, include both rising and falling periods, and differ widely in price level. The full data, model outputs and infrastructure code will be made available upon acceptance. 
We test two windows: calendar 2023, which DeepSeek V4 Pro has likely seen in training, and 2025-11-17 to 2026-11-16, which it is not expected to have seen. Every recent test period starts after DeepSeek's V4 Pro update of 13 August 2026~\cite{deepseek2026news}, so the model cannot have seen it in training (Fig.~{\ref{fig:prices}}, dashed line). In each window the last 60 observations form the held-out test window (92 for BTC, so its daily runs make 31 decisions) and the earlier observations form the training history (Fig.~{\ref{fig:prices}}, bottom).

\paragraph{Prices and portfolio conventions.}
Prices are in each listing's currency, with split adjustments reversed and dividends excluded. Every portfolio starts in cash at value 1 and holds a long-only position between 0 and 1, because short selling is restricted for most investors in the Chinese market and an inventory purchase is a long-only decision. Cash earns 0\%. A position chosen at a close applies to the next close-to-close return, and changing the position costs 0.1\% of the traded amount.

\begin{figure}[p]
\centering
\newcommand{\pab}{\textit{\textrm{[\dots]}}}
\newcommand{\bq}{\textasciigrave}
\newcommand{\al}[1]{\textit{#1}}%
\setlength{\fboxsep}{3pt}
{\raggedright\small\textbf{(a) Daily-decision prompt} (named; one prompt per decision day)\par}\smallskip
\fbox{\begin{minipage}{0.97\textwidth}\fontsize{6.2}{7.1}\selectfont\ttfamily\raggedright
You are making one trading decision in a research backtest (no real money).\\
\al{Asset: Reliance Industries (RELIANCE.NS).}\\
Trading rules: long-only. The position p is the fraction of the portfolio held in the asset, a number between 0 and 1; the rest is cash earning 0\%. A decision is made at a day's close using data up to and including that day, and is applied to the next day's return. Changing the position costs 0.1\% of the traded amount (\textbar{}change in p\textbar{}).\\
The goal is good risk-adjusted return over the coming weeks.\\[2pt]
\al{Series: Reliance Industries (RELIANCE.NS) daily closing prices in INR, oldest first:}\\
\al{date,value}\\
2023-01-02,2377.55\\
2023-01-03,2360.16\\
\pab\\
2023-10-11,2345.05\\[2pt]
\al{Today is 2023-10-11 (the last row).} Choose the position for tomorrow.\\
Reply with only a JSON object: \{"position": <number between 0 and 1>\}
\end{minipage}}
\par\smallskip
{\raggedright\small\textbf{(b) Rule-writing prompt} (named; written once from the training history)\par}\smallskip
\fbox{\begin{minipage}{0.97\textwidth}\fontsize{6.2}{7.1}\selectfont\ttfamily\raggedright
You are writing a trading policy for a research backtest (no real money).\\
\al{Asset: Reliance Industries (RELIANCE.NS), daily closes in INR (trading days).}\\
Trading rules: \textit{\textrm{[identical to (a)]}}\\[2pt]
Write a Python function \bq{}\al{policy(closes: list[float]) -> float}\bq{}. It is called once per day at the close with the full list of \al{daily closes} up to and including that day (the data below followed by the later days so far, oldest first; at least 186 values) and returns the position in [0, 1] for the next day. The goal is good risk-adjusted return over the next \textasciitilde{}3 months.\\
{\setlength{\fboxrule}{1.2pt}\fcolorbox{black}{black!12}{\parbox{0.955\linewidth}{\textrm{\textbf{Our rule-writing instruction (fixed rules):}} \textbf{Write simple fixed if-then rules with constants chosen from the training data below (for example thresholds on recent returns or moving averages). No regression and no learning at run time: the function must not fit anything to the data it receives; it only computes simple indicators and applies your fixed rules.}}}}\\
\textrm{\textit{Regression baseline, replacing the boxed sentence:}} Write a simple regression-based policy, not a complicated strategy. For example, fit a linear regression on the training data below and hard-code the fitted coefficients in the function, or fit the regression inside the function on the history it receives.\\
Constraints: pure Python; you may import only math and statistics; no other imports, no file or network access; it must run in well under 50 ms per call.\\
Reply with the function in one \bq\bq\bq{}python code block, then at most three sentences explaining it.\\[2pt]
\al{Training data (date,close), oldest first:}\\
\al{date,close}\\
2023-01-02,2377.55\\
\pab\\
2023-09-29,2345.00\\
\textrm{\textit{If validation fails, one repair turn follows:}} Your code failed validation: <error>. Reply with a corrected function in one \bq\bq\bq{}python code block.
\end{minipage}}
\par\smallskip
{\raggedright\small\textbf{(c) Anonymous framings} replace only the \textit{italic} lines above\par}\smallskip
{\fontsize{6.2}{7.1}\selectfont
\begin{tabular}{@{}>{\raggedright\arraybackslash}p{.105\textwidth}>{\raggedright\arraybackslash}p{.865\textwidth}@{}}
\toprule
\textrm{Line} & \textrm{Anonymous text, verbatim; \textbf{X} / \textbf{L} / \textbf{R} = \xd{} / log / returns-only} \\
\midrule
\textrm{Asset (a)} & \ttfamily The asset is unnamed. Days are numbered from 1. No outside information or internet is available: decide only from the series given. \\
\textrm{Asset (b)} & \ttfamily The asset is unnamed. \textrm{\textbf{X}} Its daily closing values are given below, multiplied by 1000. \textrm{\textbf{L}} The natural logarithm of its daily closing value is given below. \textrm{\textbf{R}} Only its daily returns (close-to-close fractional change) are given below; price levels are not shown. \textrm{[then, all three:]} Days are numbered from 1. No outside information or internet is available: decide only from the series given. \\
\textrm{Series (a)} & \ttfamily Series: \textrm{\textbf{X}} daily closing values of the asset, multiplied by 1000 \textrm{\textbf{L}} natural logarithm of the asset's daily closing value \textrm{\textbf{R}} the asset's daily returns (close-to-close fractional change; levels not shown)\textrm{,} oldest first: \textrm{header} day,value \textrm{(\textbf{X}, \textbf{L})} \textrm{or} day,return \textrm{(\textbf{R})} \\
\textrm{Function (b)} & \ttfamily \textrm{\textbf{X}, \textbf{L}:} \bq{}policy(closes: list[float]) -> float\bq{} \dots{} full list of daily closing values (multiplied by 1000, as below) \textrm{/} log closing values (natural log, as below) \dots{} \textrm{\textbf{R}:} \bq{}policy(returns: list[float]) -> float\bq{} \dots{} full list of daily returns (fractional, as below) \dots{} \\
\textrm{Data (b)} & \ttfamily Data (day,value), oldest first: \textrm{(\textbf{X})} Data (day,log\_value), oldest first: \textrm{(\textbf{L})} Data (day,return), oldest first: \textrm{(\textbf{R}), each followed by its header row} \\
\textrm{Today (a)} & \ttfamily Today is day 192 (the last row). \\
\bottomrule
\end{tabular}}
\caption{Verbatim prompts, illustrated with Reliance, 2023; [\dots] omits data rows. Daily prompts (a) use current history; rule prompts (b) differ in the boxed task sentence, our instruction to write fixed rules. Anonymous framings (c) replace italic lines. Dates and supplied-value counts vary with the input history.}
\label{fig:prompts}
\end{figure}

\begin{figure}[p]
\centering
\lstset{language=Python, basicstyle=\fontsize{6}{7}\selectfont\ttfamily, columns=fullflexible,
  keepspaces=true, breaklines=true, breakindent=1.5em, showstringspaces=false,
  keywordstyle=\bfseries, frame=single, framesep=2pt, rulecolor=\color{black!40},
  xleftmargin=2pt, xrightmargin=2pt, aboveskip=0pt, belowskip=0pt}
\newcommand{\ab}[1]{\textit{\textrm{[#1]}}}
\setlength{\fboxsep}{3pt}
{\raggedright\small\textbf{(a) Daily replies} to the prompts of Fig.~\ref{fig:prompts}(a), Reliance, 2023-10-11 (day 192)\par}\smallskip
{\fontsize{6.2}{7.3}\selectfont\ttfamily Named: \{"position":0\} \textrm{\textit{[after 11,403 characters of reasoning]}}\qquad Returns-only: \{"position": 0.5\}\par}
\medskip
{\raggedright\small\textbf{(b) Fixed rules:} the model writes \texttt{policy} once from the training data; the program calls it every test day\par}\smallskip
\begin{minipage}[t]{0.49\textwidth}
\textrm{\scriptsize Named, Moutai, 2023, repetition 1 (typical)}\par\vspace{1pt}
\begin{lstlisting}
def policy(closes: list[float]) -> float:
  n = len(closes)
  if n < 60:
    return 0.0
  c = closes[-1]
  ma20 = sum(closes[-20:]) / 20.0
  ma60 = sum(closes[-60:]) / 60.0
  r10 = c / closes[-11] - 1.0
  r20 = c / closes[-21] - 1.0
  if c > ma20 > ma60 and r20 > 0.0 and r10 > -0.005:
    return 1.0
  if c < ma60 or r20 < -0.02 or r10 < -0.03:
    return 0.0
  return 0.5
\end{lstlisting}
\end{minipage}\hfill
\begin{minipage}[t]{0.49\textwidth}
\textrm{\scriptsize Returns-only, Reliance, recent window}\par\vspace{1pt}
\begin{lstlisting}
import statistics
def policy(returns: list[float]) -> float:
  n = len(returns)
  if n < 50:
    return 0.0
  ret5 = sum(returns[-5:])
  ret10 = sum(returns[-10:])
  ret20 = sum(returns[-20:])
  ret50 = sum(returns[-50:])
  vol20 = statistics.stdev(returns[-20:])
  if min(returns[-3:]) < -0.030:
    return 0.0
  if vol20 > 0.020:
    return 0.0
  if (ret20 > 0.0 and ret10 > 0.0 and ret5 > -0.015
      and ret50 > -0.020):
    return 1.0
  return 0.0
\end{lstlisting}
\end{minipage}
\par\medskip
{\raggedright\scriptsize Named, Moutai, 2023, repetition 2 (50 lines, 13 \texttt{if}/\texttt{elif}; only a BTC rule is longer, with 56), shown in two columns\par}\vspace{1pt}
\begin{minipage}[t]{0.49\textwidth}
\begin{lstlisting}
import math
import statistics
def policy(closes: list[float]) -> float:
  n = len(closes)
  if n < 60:
    return 0.0
  c = closes[-1]
  ma20 = sum(closes[-20:]) / 20.0
  ma60 = sum(closes[-60:]) / 60.0
  if n >= 120:
    ma120 = sum(closes[-120:]) / 120.0
  else:
    ma120 = ma60
  if n >= 21:
    ret20 = c / closes[-21] - 1.0
    log_rets = [math.log(closes[i] / closes[i - 1])
                for i in range(n - 20, n)]
    if len(log_rets) > 2:
      vol20 = statistics.pstdev(log_rets) * math.sqrt(252.0)
    else:
      vol20 = 0.20
  else:
    ret20 = 0.0
    vol20 = 0.20
  score = 0
\end{lstlisting}
\end{minipage}\hfill
\begin{minipage}[t]{0.49\textwidth}
\begin{lstlisting}
  if c > ma20:
    score += 1
  else:
    score -= 1
  if ma20 > ma60:
    score += 1
  else:
    score -= 1
  if c > ma120 and ma60 > ma120:
    if score == 2 and ret20 > -0.001:
      pos = 1.0
    elif score == 1:
      pos = 0.5
    elif score == 0:
      pos = 0.25
    else:
      pos = 0.0
  elif c > ma120:
    pos = 0.25
  else:
    pos = 0.0
  if vol20 > 0.32:
    pos *= 0.5
  if ret20 < -0.05:
    pos *= 0.5
  return max(0.0, min(1.0, pos))
\end{lstlisting}
\end{minipage}
\caption{Verbatim daily replies and fixed rules; code comments removed, indentation shortened and long lines wrapped. The typical Moutai rule follows recall (``I recall around Sep 28 2023 close 1798.55. Oct 2023 declined?'') yet uses a generic trend filter. Across 216 rules, median length is 20 lines with 4 \texttt{if} statements; 188 use moving averages, 111 momentum look-backs and 111 volatility filters.}
\label{fig:examples}
\end{figure}
\begin{figure}[tb]
\lstset{language=Python, basicstyle=\fontsize{6}{7}\selectfont\ttfamily, columns=fullflexible,
  keepspaces=true, breaklines=true, breakindent=1.5em, showstringspaces=false,
  keywordstyle=\bfseries, frame=single, framesep=2pt, rulecolor=\color{black!40},
  xleftmargin=2pt, xrightmargin=2pt, aboveskip=0pt, belowskip=0pt}
{\raggedright\scriptsize Returns-only, Moutai, 2023, repetition 1: hard-coded coefficients\par}\vspace{1pt}
\begin{lstlisting}
import statistics
def policy(returns: list[float]) -> float:
  if len(returns) < 60:
    return 0.5
  r1 = returns[-1]
  mom5 = sum(returns[-5:])
  mom20 = sum(returns[-20:])
  mom60 = sum(returns[-60:])
  vol20 = statistics.pstdev(returns[-20:])
  score = 0.55 + 5.0 * mom60 + 3.0 * mom20 + 1.5 * mom5 - 0.4 * r1 - 1.5 * vol20
  return max(0.0, min(1.0, score))
\end{lstlisting}
\caption{A regression-baseline rule with hard-coded coefficients, verbatim with comments removed. Other regression-baseline rules refit least squares on the history at every call; the median regression-baseline rule has 48 lines against 20 for fixed rules.}
\label{fig:regexamples}
\end{figure}

\paragraph{Baselines.}
We rank the two LLM workflows with five fixed strategies, seven methods in all: B1 rebalances to 50\% every five stock trading days or seven crypto calendar days; B2 holds the asset when its 20-day moving average exceeds its 50-day average; B3 holds it when the 30-day price change is positive; B4 fits a least-squares regression on five lagged returns and holds the asset when the predicted return is positive; and B5 buys at the first test close and holds. We also use the \emph{regression baseline}, an LLM-written regression rule: the rule-writing prompt with one sentence changed to ask for a regression-based policy (Fig.~\ref{fig:regexamples}).

\paragraph{Evaluation.}
We report the compounded net return, the maximum drawdown (the largest fall from a previous peak), the turnover (the summed absolute position changes; a turnover of 4 means that four whole portfolios were bought or sold), the Sharpe ratio (the mean daily return divided by its standard deviation, that is, return per unit of risk), the volatility (the standard deviation of daily returns) and the mean position. The Sharpe ratio and volatility are annualised with $\sqrt{252}$ for stocks and $\sqrt{365}$ for cryptocurrency. Repetitions are averaged within each asset, and assets are weighted equally.
To measure what the name adds, we use the additive score $S=\sum_k(w_ka_k-c_k)$, where $a_k$ is the asset return on day $k$, $w_k$ the held weight and $c_k$ the trading cost. Writing $N$ for named and $A$ for anonymous inputs and bars for test-window means, the named-minus-anonymous gap $G$ splits exactly into

\begin{equation}
G=S_N-S_A=\underbrace{(\bar w_N-\bar w_A){\textstyle\sum_k} a_k}_{\text{exposure}}+\underbrace{{\textstyle\sum_k}(\tilde w_{Nk}-\tilde w_{Ak})\,a_k}_{\text{timing}}\underbrace{-{\textstyle\sum_k}(c_{Nk}-c_{Ak})}_{\text{cost}},
\label{eq:gap}
\end{equation}
where $\tilde w_k=w_k-\bar w$ is the held weight minus its test-window mean; exposure is holding more of the asset on average and timing is holding it on the right days. Gaps are in percentage points (pp), averaged over the anonymous framings unless stated. Confidence intervals (CIs) come from a paired moving-block bootstrap with 4,000 draws and five-day blocks, sharing days, repetitions and assets across all compared conditions.

\section{Results and Findings}\label{sec:results}
\subsection{Transformations}
The transformation must stop recognition while keeping the evaluation. Returns-only inputs do both. Recognition first: across the anonymous daily replies, the model names the asset in only 2 of 640 returns-only replies of the other eight assets, both guesses in the recent ETH window, and never names a stock under any anonymous framing. The price-level framings fare worse: ETH is guessed in 30 of 80 \xd{} and 15 of 80 log replies, without correct recall of events. Bitcoin is the exception: the model guesses it from the volatility of the series in 26 of 62 recent and 30 of 62 historical returns-only replies.

\begin{figure}[t]
\centering
\begin{tikzpicture}[x=1.0cm,y=0.29cm,font=\scriptsize]
\newcommand{\gc}[3]{%
  \pgfmathsetmacro{\pa}{min(abs(#3)/7*75,75)}%
  \pgfmathparse{#3>=0?1:0}%
  \ifnum\pgfmathresult=1 \fill[blue!\pa!white] (#2,-#1) rectangle ++(1,-1);%
  \else \fill[red!\pa!white] (#2,-#1) rectangle ++(1,-1);\fi
  \draw[black!30] (#2,-#1) rectangle ++(1,-1);
  \node at (#2+0.5,-#1-0.5) {$#3$};}
\foreach \lab [count=\i from 0] in {ETH,SOL,BTC,Moutai,Ping An,CATL,Reliance,TCS,HDFC}
  \node at (\i+0.5,0.6) {\lab};
\foreach \lab [count=\i from 0] in {\xd,Log,Returns-only}
  {\node[anchor=east] at (0,-\i-0.5) {\lab}; \node[anchor=east] at (0,-\i-4.5) {\lab};}
\node[anchor=east,font=\scriptsize\bfseries] at (-1.05,-1.5) {Daily};
\node[anchor=east,font=\scriptsize\bfseries] at (-1.05,-5.5) {Rules};
\gc{0}{0}{+2.45}\gc{1}{0}{+5.31}\gc{2}{0}{+0.16}
\gc{0}{1}{+4.90}\gc{1}{1}{+2.66}\gc{2}{1}{+1.38}
\gc{0}{3}{-0.93}\gc{1}{3}{+1.42}\gc{2}{3}{+3.38}
\gc{0}{4}{-4.68}\gc{1}{4}{-5.71}\gc{2}{4}{-0.98}
\gc{0}{5}{-1.38}\gc{1}{5}{+6.05}\gc{2}{5}{+2.82}
\gc{0}{6}{-1.84}\gc{1}{6}{+2.37}\gc{2}{6}{-4.05}
\gc{0}{7}{-3.29}\gc{1}{7}{-6.93}\gc{2}{7}{-0.14}
\gc{0}{8}{+2.83}\gc{1}{8}{+3.55}\gc{2}{8}{-0.84}
\gc{0}{2}{+1.04}\gc{1}{2}{-1.59}\gc{2}{2}{+10.10}
\gc{4}{0}{+0.41}\gc{5}{0}{+0.22}\gc{6}{0}{-0.75}
\gc{4}{1}{+3.49}\gc{5}{1}{+5.19}\gc{6}{1}{+2.09}
\gc{4}{3}{-0.92}\gc{5}{3}{-1.60}\gc{6}{3}{-4.49}
\gc{4}{4}{-0.51}\gc{5}{4}{+1.00}\gc{6}{4}{+0.31}
\gc{4}{5}{-1.67}\gc{5}{5}{+0.24}\gc{6}{5}{-2.27}
\gc{4}{6}{+3.05}\gc{5}{6}{+1.05}\gc{6}{6}{+1.01}
\gc{4}{7}{+4.70}\gc{5}{7}{+3.17}\gc{6}{7}{-0.31}
\gc{4}{8}{+1.38}\gc{5}{8}{+0.22}\gc{6}{8}{-2.60}
\gc{4}{2}{+11.22}\gc{5}{2}{+4.65}\gc{6}{2}{+4.15}
\end{tikzpicture}
\caption{Recent compounded-return gaps per asset (named minus anonymous, pp; blue: named higher).}
\label{fig:gaps}
\end{figure}

\begin{table}[t]
\caption{Recent-window rank correlations of the seven methods against named inputs, and mean absolute additive gaps, under anonymous inputs.}
\label{tab:transforms}
\centering\footnotesize
\begin{tabular}{@{}lrrrrr@{}}
\toprule
& \multicolumn{2}{c}{Return rank correlation} & Sharpe rank & \multicolumn{2}{c}{Mean $|G|$ (pp)} \\
\cmidrule(lr){2-3}\cmidrule(l){5-6}
Framing & Mean & Minimum & Mean & Daily & Rules \\
\midrule
\xd & .95 & .86 & .91 & 2.7 & 3.0 \\%
Log & .89 & .61 & .88 & 4.1 & 2.0 \\%
Returns-only & .95 & .86 & .89 & 2.8 & 2.0 \\%
\bottomrule
\end{tabular}
\end{table}

Preservation second: Table~\ref{tab:transforms} shows that with returns-only inputs the recent-window return ranking of the seven methods has a mean Spearman correlation of 0.95 with the named ranking, at least 0.86 for every asset, and the Sharpe ranking 0.89. The mean absolute gap is 2.8 pp for daily decisions and 2.0 pp for rules. Figure~\ref{fig:gaps} shows it per asset: the sign varies, named inputs lead in 15 of 27 daily cells and 18 of 27 rule cells, and no asset but BTC (11.2 pp) gains more than 7 pp from its name. The framings do not differ significantly in their gaps, while only returns-only removes the price level. Hence, returns-only inputs make the model unable to recognise the asset, Bitcoin aside, while preserving the evaluation.

\subsection{Rule Writing against Daily Decisions}
\begin{figure}[t]
\centering
\begin{tikzpicture}
\begin{groupplot}[
  group style={group size=4 by 2,horizontal sep=0.95cm,vertical sep=0.45cm,xticklabels at=edge bottom},
  scale only axis,width=2.05cm,height=1.15cm,clip=false,
  ybar=0pt,/pgf/bar width=3.1pt,enlarge x limits=0.18,
  xtick=data,symbolic x coords={N,X,L,R},xticklabels={N,X,L,R},
  xtick pos=bottom,ytick pos=left,xtick style={draw=none},
  x tick label style={font=\scriptsize},y tick label style={font=\tiny},
  title style={font=\scriptsize\bfseries,yshift=-0.8ex,text height=1.6ex,text depth=0.4ex},
  ylabel style={font=\scriptsize,yshift=-0.6ex},
  ymajorgrids,grid style={black!10},axis line style={black!60},
  legend style={font=\scriptsize,draw=none,legend columns=3,/tikz/every even column/.append style={column sep=6pt}},
  legend image code/.code={\draw[#1] (0cm,-0.07cm) rectangle (0.25cm,0.1cm);},
  every axis plot/.append style={draw=black,line width=0.3pt},
]
\nextgroupplot[title={Return (\%)},ylabel={Recent},ymin=-13,ymax=3.5,ytick={-10,-5,0},legend to name=rulesleg]
\addplot[fill=white] coordinates {(N,-1.2) (X,-1.1) (L,-2.0) (R,-2.5)};
\addplot[fill=black] coordinates {(N,2.3) (X,-0.1) (L,0.7) (R,2.6)};
\addplot[fill=black!40] coordinates {(N,-3.3) (X,-3.7) (L,-4.2) (R,-4.9)};
\legend{Daily decisions,Rule writing (ours),Regression baseline}
\node[font=\tiny,anchor=south,inner sep=1pt] at%
(rel axis cs:0.132,0.01) {8/9};
\node[font=\tiny,anchor=south,inner sep=1pt] at%
(rel axis cs:0.377,0.01) {5/9};
\node[font=\tiny,anchor=south,inner sep=1pt] at%
(rel axis cs:0.623,0.01) {6/9};
\node[font=\tiny,anchor=south,inner sep=1pt] at%
(rel axis cs:0.868,0.01) {8/9};
\draw[densely dashed,line width=0.6pt] ({rel axis cs:0,0} |- {axis cs:N,-7.2}) -- ({rel axis cs:1,0} |- {axis cs:N,-7.2});
\node[font=\tiny,anchor=south west,inner sep=1pt] at ({rel axis cs:0,0} |- {axis cs:N,-7.2}) {B5};
\nextgroupplot[title={Sharpe ratio},ymin=-1.8,ymax=0.4]
\addplot[fill=white] coordinates {(N,-0.65) (X,-0.58) (L,-0.92) (R,-0.84)};
\addplot[fill=black] coordinates {(N,0.23) (X,-0.50) (L,-0.34) (R,0.18)};
\addplot[fill=black!40] coordinates {(N,-1.05) (X,-1.03) (L,-0.98) (R,-1.51)};
\nextgroupplot[title={Max drawdown (\%)},ymin=-11,ymax=0]
\addplot[fill=white] coordinates {(N,-7.4) (X,-8.4) (L,-9.1) (R,-6.4)};
\addplot[fill=black] coordinates {(N,-5.8) (X,-6.8) (L,-6.3) (R,-5.4)};
\addplot[fill=black!40] coordinates {(N,-8.3) (X,-9.4) (L,-10.6) (R,-8.8)};
\nextgroupplot[title={Turnover},ymin=0,ymax=10]
\addplot[fill=white] coordinates {(N,4.33) (X,5.45) (L,5.98) (R,4.58)};
\addplot[fill=black] coordinates {(N,3.55) (X,4.10) (L,3.89) (R,4.58)};
\addplot[fill=black!40] coordinates {(N,4.72) (X,7.22) (L,5.65) (R,9.36)};
\nextgroupplot[ylabel={Historical},ymin=0,ymax=38]
\addplot[fill=white] coordinates {(N,30.6) (X,18.2) (L,24.0) (R,22.1)};
\addplot[fill=black] coordinates {(N,23.0) (X,19.5) (L,20.1) (R,13.6)};
\addplot[fill=black!40] coordinates {(N,15.5) (X,15.0) (L,15.9) (R,13.7)};
\node[font=\tiny,anchor=north,inner sep=1pt] at%
(rel axis cs:0.132,0.99) {2/9};
\node[font=\tiny,anchor=north,inner sep=1pt] at%
(rel axis cs:0.377,0.99) {5/9};
\node[font=\tiny,anchor=north,inner sep=1pt] at%
(rel axis cs:0.623,0.99) {5/9};
\node[font=\tiny,anchor=north,inner sep=1pt] at%
(rel axis cs:0.868,0.99) {3/9};
\draw[densely dashed,line width=0.6pt] ({rel axis cs:0,0} |- {axis cs:N,25.2}) -- ({rel axis cs:1,0} |- {axis cs:N,25.2});
\nextgroupplot[ymin=0,ymax=2.5]
\addplot[fill=white] coordinates {(N,2.44) (X,1.74) (L,1.48) (R,1.99)};
\addplot[fill=black] coordinates {(N,1.84) (X,1.51) (L,1.69) (R,1.40)};
\addplot[fill=black!40] coordinates {(N,1.02) (X,0.89) (L,0.85) (R,0.60)};
\nextgroupplot[ymin=-8,ymax=0]
\addplot[fill=white] coordinates {(N,-5.4) (X,-5.1) (L,-6.2) (R,-5.1)};
\addplot[fill=black] coordinates {(N,-4.8) (X,-5.1) (L,-6.0) (R,-5.4)};
\addplot[fill=black!40] coordinates {(N,-6.3) (X,-6.8) (L,-7.0) (R,-6.7)};
\nextgroupplot[ymin=0,ymax=8]
\addplot[fill=white] coordinates {(N,2.80) (X,5.62) (L,5.73) (R,5.75)};
\addplot[fill=black] coordinates {(N,3.09) (X,4.61) (L,4.70) (R,5.33)};
\addplot[fill=black!40] coordinates {(N,4.94) (X,7.09) (L,6.08) (R,6.36)};
\end{groupplot}
\node[anchor=south] at ([yshift=13pt]$(group c1r1.north)!0.5!(group c4r1.north)$) {\pgfplotslegendfromname{rulesleg}};
\end{tikzpicture}
\caption{Rule writing against daily decisions: nine-asset means for named (N), \xd{} (X), log (L) and returns-only (R) inputs, recent window (top) and historical window (bottom). $k/9$ counts the assets where the fixed rule returns more than daily decisions; dashed: B5, buy-and-hold (Sect.~\ref{sec:method}; $-7.2\%$ recent, $+25.2\%$ historical).}
\label{fig:rules}
\end{figure}
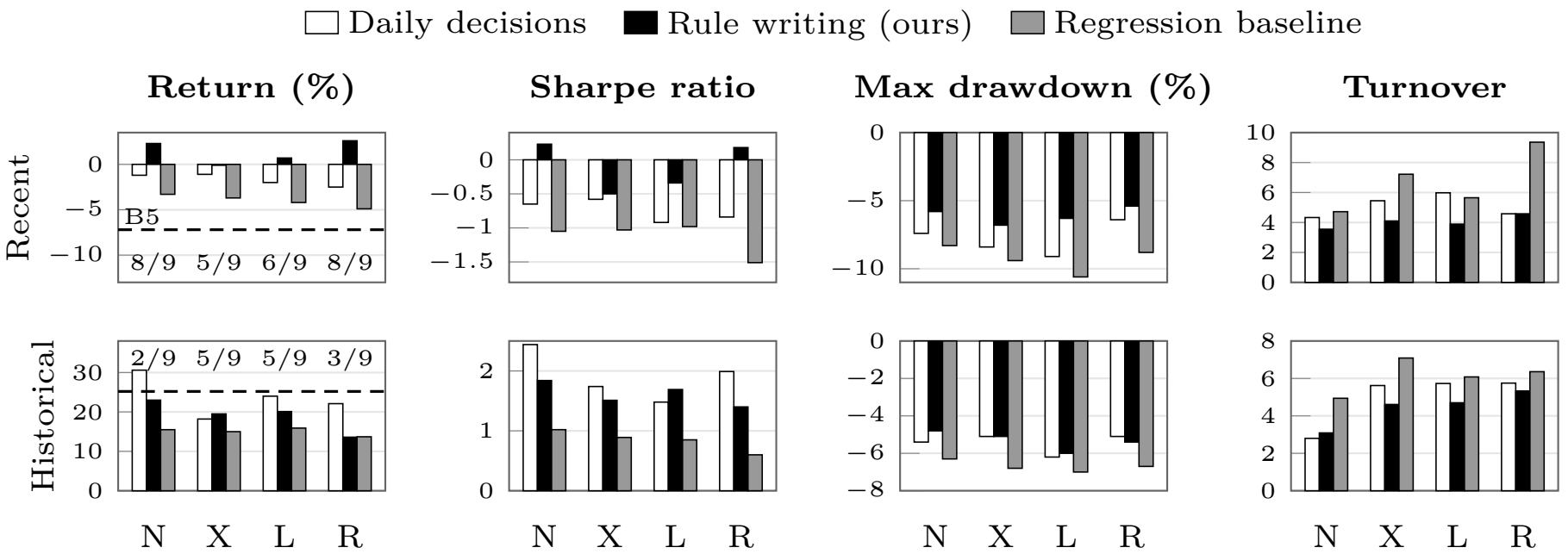

 Figure~\ref{fig:rules} sets rule writing against daily decisions. In the recent window, the written rules have a higher mean return than daily decisions in all four framings, winning 27 of 36 asset--framing pairs on return and 24 of 36 on Sharpe ratio. They need one call of about 15k tokens per run, against 20 calls (31 for BTC) and 229k tokens for daily decisions. Each daily decision needs its own call because it must see the newest price. One call costs about 11k tokens, close to the 15k of writing a rule, so the difference comes from the number of calls; deciding every third day already cuts this number threefold, and it grows with the test length. In the historical window the order reverses for named inputs, with daily decisions at $+30.6\%$ against $+23.0\%$ for rules, part of the memory effect measured in Section~\ref{sec:cheat}.

 The rules also carry less risk in the recent window: turnover and drawdown are lower in all four framings and volatility in two (historical: three, two and four). With returns-only inputs the rules hold a mean recent-window position of .26 against .24 for daily decisions, so their higher return does not come from holding more of the asset.

\begin{table}[t]
\caption{Return (\%) by window and price direction over the test period (number of assets), four-framing means; wins: assets where the rule beats daily decisions; tokens: thousands per run; B1--B5 as in Sect.~\ref{sec:method}, B5 buys and holds.}
\label{tab:updown}
\centering\footnotesize
\setlength{\tabcolsep}{3pt}
\begin{tabular}{@{}llrrrrcrr@{}}
\toprule
& & \multicolumn{4}{c}{Return (\%)} & & \multicolumn{2}{c}{Tokens (k)} \\
\cmidrule(lr){3-6}\cmidrule(l){8-9}
Window & Price & Rule & Daily & B1--B4 best & B5 & Wins & Rule & Daily \\
\midrule
Historical & Falling (3) & $-2.1$ & $-1.0$ & $-3.1$ & $-11.9$ & 1/3 & 15.9 & 192.8 \\
           & Rising (6)  & $+29.6$ & $+36.0$ & $+42.1$ & $+43.7$ & 0/6 & 14.6 & 235.2 \\
Recent     & Falling (3) & {\boldmath$-4.2$} & $-8.6$ & $-9.7$ & $-35.6$ & 3/3 & 13.8 & 212.4 \\
           & Rising (6)  & {\boldmath$+4.2$} & $+1.8$ & $+6.4$ & $+7.0$ & 4/6 & 16.0 & 249.9 \\
\bottomrule
\end{tabular}
\end{table}

Table~\ref{tab:updown} splits each window by the direction of the price. On the recent, unseen data the rules beat daily decisions in all three falling assets ($-4.2\%$ against $-8.6\%$) and in four of six rising ones. In the historical window daily decisions lead in both directions.

The written rules also beat the LLM-written regression baseline (Fig.~\ref{fig:rules}, grey bars), with a higher mean return in all four recent framings. Pooled over framings, the regression baseline minus the fixed rules is $-5.7$ pp, CI $[-10.7,-0.8]$, with 0.009 of the bootstrap draws above zero, in the recent window, and $-3.6$ pp, CI $[-9.2,+0.7]$, in the historical window. The regression baseline also trades more and loses more from its peaks in every framing--window cell.%

\subsection{Quantifying the Model's Cheating}\label{sec:cheat}
Here, cheating means using remembered information about the test period beyond the supplied history. We measure it by the named-minus-anonymous gap and its components (Table~\ref{tab:memory}) and by explicit recall in the model's chain of thought (CoT).

\begin{table}[t]
\caption{What the name adds: named-minus-anonymous additive gap (pp) over the anonymous framings, with paired 95\% CI, exposure and timing (Eq.~\ref{eq:gap}); bold: CI excludes zero; cost lies in $[0.0,+0.5]$ pp.}
\label{tab:memory}
\centering\footnotesize
\setlength{\tabcolsep}{2pt}
\begin{tabular}{@{}llrcrr@{\hspace{6pt}}rcrr@{}}
\toprule
& & \multicolumn{4}{c}{Historical window (2023)} & \multicolumn{4}{c}{Recent window (2025--2026)} \\
\cmidrule(lr){3-6}\cmidrule(l){7-10}
Group & Arm & Gap & 95\% CI & Exp. & Timing & Gap & 95\% CI & Exp. & Timing \\
\midrule
All assets & Daily & {\boldmath$+6.6$} & $[+2.8,+13.9]$ & $+5.6$ & $+0.7$ & $+0.8$ & $[-2.3,+4.0]$ & $+0.6$ & $+0.1$ \\
           & Rules & $+3.5$ & $[-1.1,+11.0]$ & $+3.8$ & $-0.5$ & $+1.2$ & $[-1.4,+4.3]$ & $-0.4$ & $+1.6$ \\
Stocks     & Daily & {\boldmath$+3.9$} & $[+1.6,+7.8]$  & $+1.2$ & $+2.5$ & $-0.4$ & $[-4.2,+3.6]$ & $+0.4$ & $-1.0$ \\
           & Rules & $+0.8$          & $[-0.8,+2.7]$  & $+0.7$ & $-0.1$ & $+0.1$ & $[-2.6,+3.2]$ & $-0.4$ & $+0.4$ \\
Crypto     & Daily & {\boldmath$+12.2$} & $[+1.9,+29.5]$ & $+14.6$ & $-2.9$ & $+3.1$ & $[-1.2,+7.6]$ & $+0.9$ & $+2.2$ \\
           & Rules & $+8.8$ & $[-4.2,+26.6]$ & $+10.0$ & $-1.5$ & $+3.4$ & $[-1.6,+9.7]$ & $-0.4$ & $+3.8$ \\
\bottomrule
\end{tabular}
\end{table}

The model does cheat, and cheating raises its return. In the historical window named inputs add $+6.6$ pp to daily decisions over all assets, CI $[+2.8,+13.9]$, while in the recent window the gaps of both workflows are close to zero. On stocks, the rules suppress this gain: the historical gap is $+3.9$ pp, CI $[+1.6,+7.8]$, for daily decisions, of which $+2.5$ pp is timing, and $+0.8$ pp, CI $[-0.8,+2.7]$, for rules. The paired daily-minus-rules difference is $+3.1$ pp, CI $[0.0,+7.6]$, with 0.976 of the bootstrap draws above zero, and its timing component is $+2.6$ pp, CI $[-0.1,+6.6]$.

The CoT shows where the gain comes from. In the historical window, 14 to 28 of the 40 named daily replies per asset, and 23 of 62 for BTC, explicitly recall the period, while the matches in the recent window are generic phrases. Rule writing still allows recall at design time: 12 of the 27 named historical rule replies match the same pattern, and the Moutai reply recalls the period before writing a generic trend filter (Fig.~\ref{fig:examples}). The frozen rule then acts on the numbers alone, so the recalled outcome cannot steer the position on each test day, consistent with the smaller timing component for rules.

Cryptocurrency keeps a second channel. The historical daily gap is $+12.2$ pp, CI $[+1.9,+29.5]$, driven by exposure ($+14.6$ pp). The rules gap is $+8.8$ pp, CI $[-4.2,+26.6]$, mostly exposure ($+10.0$ pp), consistent with staying long in a famous coin: SOL's named rule holds a mean position of .95 against .67 under anonymous inputs, while BTC's rules show no such gap ($-1.3$ pp). 

\subsection{Limitations and Next Steps}
The study uses one model family, long-only single-asset portfolios, daily closes and three cryptocurrencies; it does not test an aggregate market index such as the S\&P~500. Next steps are short positions, higher frequencies, multi-asset portfolios and the slippage the fixed fee omits.

\section{Conclusion}\label{sec:conclusion}
In this research, we propose a rule-writing workflow for LLM trading agents whose model may remember the test period, together with a testing environment for their backtests, and show on three markets that they measure and limit this memory. We find that (1) returns-only inputs hide the asset, Bitcoin aside, while preserving the ranking and the returns of the methods; (2) telling the LLM to output fixed written rules improves recent-window returns over daily decisions, with lower turnover and drawdown and 15 times fewer tokens (15k against 229k per run); the rules halve the loss when recent prices fall ($-4.2\%$ against $-8.6\%$) and also outperform an LLM-written regression baseline; and (3) writing rules suppresses the historical named-input advantage on stocks, mainly in its timing, even when the model recalls the period. Further work will give the agent more freedom and test other model families. More generally, the workflow applies to autonomous LLM agents acting on time series, for example on weather forecasts and the actions linked to them, where a date and place let the model recall the storm that followed. It matters most where the LLM is not optimised for the task but runs fully autonomously in production, as the backtest is then the evidence for deployment and a written rule can be checked before it acts.

\begin{credits}
\subsubsection{\ackname} API access and the experimental infrastructure were provided by YH Intelligence Technology. The experiments were conducted with the aid of Claude (Anthropic, Opus 5.5) and tested on DeepSeek V4 Pro.
\end{credits}

\bibliographystyle{splncs04unsrt}%
\bibliography{refs}

\end{document}